\documentclass[twoside,twocolumn,english,pra,aps,superscriptaddress]{revtex4-1}
\usepackage[T1]{fontenc}
\usepackage{graphicx}
\graphicspath{{figures/}}
\usepackage{color}
\usepackage{babel}
\usepackage{bbm}
\usepackage{textcomp}
\usepackage{amssymb,amsfonts,mathrsfs}
\usepackage{amsthm}
\usepackage{amsmath}
\usepackage{graphicx}
\usepackage{ulem}
\usepackage[unicode=true,pdfusetitle,
 bookmarks=true,bookmarksnumbered=false,bookmarksopen=false,
 breaklinks=false,pdfborder={0 0 0},backref=false,colorlinks=true]
 {hyperref}

\begin{document}
\title{Finite-time scaling in measurement-altered quantum criticality}
\author{Xi-Dan Hu}
\affiliation{Guangdong Provincial Key Laboratory of Magnetoelectric Physics and Devices, Sun Yat-sen University, Guangzhou 510275, China}%
\affiliation{School of Physics, Sun Yat-sen University, Guangzhou 510275, China}%

\author{Jiaqiang Li}
\affiliation{Guangdong Provincial Key Laboratory of Magnetoelectric Physics and Devices, Sun Yat-sen University, Guangzhou 510275, China}%
\affiliation{School of Physics, Sun Yat-sen University, Guangzhou 510275, China}%

\author{Shuai Yin}
\email{yinsh6@mail.sysu.edu.cn}
\affiliation{Guangdong Provincial Key Laboratory of Magnetoelectric Physics and Devices, Sun Yat-sen University, Guangzhou 510275, China}%
\affiliation{School of Physics, Sun Yat-sen University, Guangzhou 510275, China}%

\begin{abstract}
Measurement-altered quantum criticality demonstrates that measurements near a quantum critical point can profoundly alter quantum criticality. Given its theoretical significance for quantum many-body systems and its potential applications in quantum devices, this phenomenon has attracted considerable attention. To date, however, studies in this direction have focused primarily on its steady-state properties. Here, we investigate the nonequilibrium scaling properties in measurement-altered quantum criticality under finite-rate driving. In conventional phase transitions, such driven dynamics is described by the Kibble-Zurek mechanism (KZM) and the full finite-time scaling (FTS). By taking the one-dimensional transverse-field Ising model as an example, we explore how half-chain entanglement entropy depends on the driving rate $R$ with measurement strength $\lambda$. For longitudinal measurements, we find that the measurement-induced change in entanglement entropy exhibits universal scaling as a function of $\lambda R^{-7/16}$ for fixed $RL^2$, with $L$ the system size. For transverse measurements, we show that the  entanglement entropy satisfies $S\propto [-c_{\mathrm{eff}}(\lambda)/12]\ln(R)$ with $c_{\mathrm{eff}}$ the effective central charge. The generalized FTS forms of the entanglement entropy for both kinds of measurements are further obtained. Our study of the nonequilibrium dynamics of measurement-altered quantum criticality extends the reach of the Kibble-Zurek mechanism and finite-time scaling, and sheds new light on measurement-altered quantum criticality.

\end{abstract}

\maketitle

\section{Introduction}\label{s1}

Measurement is not only a fundamental problem in quantum mechanics, but also an indispensable ingredient of emerging quantum technologies. Quantum measurements provide a powerful means of manipulating quantum many-body states and can be exploited to prepare states with long-range entanglement~\cite{PiroliLorenzo2021,LuTsungCheng2022,ZhuGuoYi2023,TantivasadakarnNathanan2023,TantivasadakarnNathanan2024}. Near a quantum critical point, quantum measurements can also modify the universal scaling properties of quantum critical states, giving rise to the concept of measurement-altered quantum criticality~\cite{GarrattSamuelJ2023,WeinsteinZack2023,YangZhou2023,XinyuSun2023,MurcianoSara2023,SalaPablo2024,NausStephen2026,KhannaKabir2026}.

One-dimensional quantum critical systems provide a natural setting for investigating measurement-altered quantum criticality. In one-dimensional quantum critical systems described by conformal field theory (CFT), the ground-state entanglement entropy scales logarithmically with subsystem size, with a universal coefficient determined by the central charge and the bipartition geometry~\cite{HolzheyChristoph1994,VidalG2003,CalabresePasquale2004}. Recent studies of Luttinger liquids and critical Ising chains have revealed that the effects of local measurements on critical correlations and entanglement depend on both the measured observables and the treatment of measurement outcomes~\cite{GarrattSamuelJ2023,XinyuSun2023,WeinsteinZack2023,YangZhou2023,MurcianoSara2023,KumarAbhishek2026,KhannaKabir2026,KhannaKabir2026b}. In the continuum field-theoretic description, a single round of local measurements can be represented by a defect localized at a fixed imaginary-time slice~\cite{GarrattSamuelJ2023,WeinsteinZack2023,YangZhou2023,LeeJongYeon2023,SalaPablo2024}. Under postselection on spatially uniform measurement outcomes, the effects of different measured observables can be understood in terms of the renormalization-group (RG) analyses of the corresponding defects. For the critical transverse-field Ising chain, longitudinal measurements correspond to a relevant defect perturbation, leading to area-law entanglement in the long-distance limit~\cite{YangZhou2023}. By contrast, transverse measurements correspond to an exactly marginal defect perturbation, preserving logarithmic entanglement scaling away from the projective limit but with an effective central charge $c_{\mathrm{eff}}$ that depends on the measurement strength~\cite{WeinsteinZack2023,YangZhou2023,EislerV2010,PeschelIngo2012}.

On the other hand, nonequilibrium critical dynamics constitutes an important line of research in the study of conventional phase transitions: it is not only a fundamental problem in statistical physics, but also of considerable value for the experimental probing of universal critical behavior. For driven dynamics, the Kibble-Zurek mechanism (KZM) provides a fundamental framework for understanding the generation of topological defects after the finite-rate driving~\cite{KibbleTWB1976,ZurekWojciechH1985,PolkovnikovAnatoli2005,ZurekWojciechH2005,DziarmagaJacek2005,DziarmagaJacek2010,PolkovnikovAnatoli2011,ChandranAnushya2012,KeeslingAlexander2019}. Moreover, as an extension of the KZM, the FTS theory has been established to describe scaling behaviors throughout the whole process in the critical region~\cite{ZhongFan2005,GongShurong2010,HuangXianzhi2010,YinShuai2013,HuangYingyi2014,SotoGarciaJose2024,ZhangTao2025,LiuJingWen2025}. The FTS theory has been extended to a wide range of classical and quantum critical phenomena, including situations beyond the conventional adiabatic-impulse scenario~\cite{YinShuai2014,HuangYingyi2016,YinShuai2017,HuangRuiZhen2020,ShuYuRong2025,ZengZhi2025,WangTingLong2025,WangHanteng2025,WangHanteng2025,LiuJingWen2025,WangWantao2026,YinShuai2026,WangWantao2026b}. Beyond conventional local observables, quantum entanglement also exhibits universal scaling behavior under finite-rate driving~\cite{CincioLukasz2007,HuQijun2015,FrancuzAnna2016,ZhaiLiangJun2016,CaputaPawel2017,CaoXuanmin2018,KangYaoTai2020,ShenChangYu2026}. In particular, it was shown that for one-dimensional quantum systems driven linearly to a critical point, the half-chain entanglement entropy exhibits logarithmic scaling with the driving rate $R$ as $S=-\frac{c}{6r}\ln R+O(1)$, where $c$ is the central charge and $r=z+1/\nu$, with $z$ and $\nu$ being the dynamic and correlation length exponents, is the dimension of $R$ ~\cite{CaoXuanmin2018}. Two natural questions arise from these developments: what are the properties of the nonequilibrium dynamics of measurement-altered quantum criticality, and does FTS still apply?

In this paper, we investigate the nonequilibrium dynamics of the measurement-altered quantum criticality under finite-rate driving. Focusing on the one-dimensional transverse-field Ising chain, we study the effects of local measurements on entanglement scaling using matrix product state (MPS) simulations~\cite{UlrichSchollwock2011}. Starting from the paramagnetic ground state, we linearly drive the system to the quantum critical point and subsequently perform longitudinal or transverse measurements with postselection on spatially uniform measurement outcomes. For longitudinal measurements, we find that, in the weak-measurement regime, the measurement-induced change in the half-chain entanglement entropy exhibits universal FTS form in which the measurement strength $\lambda$ can be rescaled by $R$ as $\lambda R^{-7/16}$ and $RL^2$. This scaling behavior is consistent with the relevance of the corresponding measurement-induced defect and its associated RG scaling exponent in the equilibrium critical state~\cite{YangZhou2023}. By contrast, for transverse measurements, the postmeasurement entanglement entropy retains its logarithmic scaling with the driving rate as $S=(-c_{\mathrm{eff}}/12)\ln R$, where the effective central charge $c_{\mathrm{eff}}$ depends on the measurement strength, in qualitative agreement with the equilibrium prediction~\cite{YangZhou2023}. Moreover, the subleading contribution to the entanglement entropy is described by a scaling function of $\lambda$ and $RL^2$. In contrast to the longitudinal case, the measurement strength enters the scaling function without rate-dependent rescaling, consistent with the exactly marginal nature of the corresponding defect in the equilibrium critical state~\cite{YangZhou2023}. These results extend the study of measurement-altered quantum criticality to driven nonequilibrium settings and suggest that the distinct RG results for measurement-induced defects in equilibrium critical states are reflected in nonequilibrium entanglement scaling within the framework of FTS.

The remainder of this paper is organized as follows. Section~\ref{s2} introduces the model and the driving and measurement protocols. In Secs.~\ref{s3} and~\ref{s4}, we investigate the effects of longitudinal and transverse measurements on entanglement scaling in nonequilibrium states, respectively. We summarize and discuss our results in Sec.~\ref{s5}.

\section{Model and protocols}\label{s2}

\subsection{Model and driving protocol}\label{s2a}

We consider the one-dimensional transverse-field Ising model described by the Hamiltonian
\begin{equation}
    H(h)=-J\sum_{j=1}^{L-1}Z_jZ_{j+1}
         -h\sum_{j=1}^{L}X_j ,
    \label{eq:ising}
\end{equation}
where $X_j$ and $Z_j$ are Pauli operators at site $j$, $J>0$ is the ferromagnetic exchange coupling, and $h$ is the transverse field. The length of the chain is $L$ and the open boundary condition is imposed. Throughout this work, we set $J=\hbar=1$. In the thermodynamic limit, the model undergoes a continuous quantum phase transition at $h_c=1$, separating the ferromagnetic phase ($0\leq h<h_c$) from the paramagnetic phase ($h>h_c$). Near the critical point, the equilibrium correlation length and the bulk excitation gap scale as $\xi_{\mathrm{eq}}\sim |h-h_c|^{-\nu}$ and $\Delta_{\mathrm{bulk}}\sim\xi_{\mathrm{eq}}^{-z}$, respectively, with the correlation-length exponent $\nu=1$ and the dynamic exponent $z=1$.

Starting from the paramagnetic ground state at $h_i=2$, we drive the system to the quantum critical point by linearly decreasing the transverse field according to
\begin{equation}
    h(t)=h_i-Rt,\qquad 0\leq t\leq t_f,
    \label{eq:ramp}
\end{equation}
where $R>0$ is the driving rate and $t_f=(h_i-h_c)/R=1/R$ is the final time at which $h(t_f)=h_c$. The system evolves unitarily throughout the driving process. We denote the resulting nonequilibrium state at the critical point by $|\psi_R\rangle$. As an equilibrium reference, we also consider the ground state $|\psi_0\rangle$ of the critical Hamiltonian $H(h_c)$ at the same system size.

All numerical simulations are performed using MPSs~\cite{UlrichSchollwock2011} with the ITensor library~\cite{FishmanMatthew2022}. The initial and reference ground states are obtained using the density matrix renormalization group (DMRG)~\cite{WhiteStevenR1992}, with the maximum bond dimension gradually increased to 256 and a typical truncation cutoff of $10^{-14}$. The unitary time evolution is performed using the two-site time-dependent variational principle (TDVP)~\cite{HaegemanJutho2016}, with a time step $\delta t=0.02$, a maximum bond dimension of 256, and a truncation cutoff of $10^{-14}$. We check the convergence of the ground-state calculations with respect to the bond dimension and that of the time-evolution results with respect to both the time step and bond dimension.

\subsection{Measurement protocol}\label{s2b}

After state preparation, we perform a single round of local measurements of either the longitudinal ($Z_j$) or transverse ($X_j$) spin component on all sites. For a measurement outcome $m=\pm1$ at site $j$, the corresponding Kraus operator is given by~\cite{YangZhou2023}
\begin{equation}
    M_{j,m}^{(v)}
    =\frac{\mathbb{I}+m\lambda v_j}
    {\sqrt{2(1+\lambda^2)}},
    \qquad v=X,Z.
    \label{eq:kraus}
\end{equation}
The Kraus operators define a generalized measurement and satisfy the completeness relation
$\sum_{m=\pm1}M_{j,m}^{(v)\dagger}M_{j,m}^{(v)} =\mathbb{I}$. The parameter $\lambda\in[0,1]$ controls the measurement strength. At $\lambda=0$, the Kraus operators are proportional to the identity and leave the normalized state unchanged, whereas at $\lambda=1$, they reduce to projectors onto the eigenstates of $v_j$.

For both measurement types, we postselect on the spatially uniform outcome $m_j=+1$ for all sites. The corresponding measurement operator for the entire chain is
\begin{equation}
    K_{v,+}=\prod_{j=1}^{L}M_{j,+}^{(v)}.
    \label{eq:measurement_operator}
\end{equation}
The normalized postmeasurement state is then given by
\begin{equation}
    |\psi_{v,+}(\lambda,R)\rangle
    =\frac{K_{v,+}|\psi_R\rangle}
    {\sqrt{p_{v,+}(\lambda,R)}},
    \label{eq:state}
\end{equation}
where $p_{v,+}(\lambda,R) =\langle\psi_R|K_{v,+}^{\dagger}K_{v,+}|\psi_R\rangle$ is the probability of the selected outcome, assumed to be nonzero. The same measurement protocol is applied to the critical ground state $|\psi_0\rangle$, for which we use $R=0$ as a label for the equilibrium preparation.

For longitudinal measurements, the measurement operators corresponding to the two spatially uniform outcomes are related by the global Ising symmetry $P=\prod_{j=1}^{L}X_j$, under which $PK_{Z,+}P=K_{Z,-}$, with $K_{Z,-}=\prod_{j=1}^{L}M_{j,-}^{(Z)}$. Since both the critical ground state and the states generated by finite-rate driving have definite Ising parity, the corresponding postmeasurement states are related by $P$ and therefore have identical entanglement entropies.

\subsection{Entanglement entropy and its FTS form in the absence of measurements}\label{s2c}

To characterize entanglement, we bipartition the chain of even length $L$ into two equal subsystems, with $A$ denoting the left half and $\bar{A}$ the right half. The reduced density matrix of subsystem $A$ is given by $\rho_A=\operatorname{Tr}_{\bar{A}}|\psi_{v,+}(\lambda,R)\rangle\langle\psi_{v,+}(\lambda,R)|$, and the corresponding entanglement entropy is defined as
\begin{equation}
    S_v(\lambda,L,R)=-\operatorname{Tr}_A(\rho_A\ln\rho_A).
    \label{eq:entropy}
\end{equation}
In the MPS representation, the entanglement entropy is evaluated directly from the Schmidt coefficients across the central bond.

At $\lambda=0$, the entanglement entropy is independent of the measurement type, and we denote it by $S(0,L,R)$. In equilibrium, the half-chain entanglement entropy under open boundary conditions scales as~\cite{HolzheyChristoph1994,VidalG2003,CalabresePasquale2004}
\begin{equation}
    S(0,L,0)=\frac{c}{6}\ln L+s_0,
    \label{eq:equilibrium_entropy}
\end{equation}
where $c=1/2$ is the central charge of the Ising conformal field theory, $s_0$ is a nonuniversal constant, and the correction term vanishes as $L\rightarrow\infty$. This equilibrium scaling behavior provides a reference for characterizing the entanglement properties of states generated by finite-rate driving.

In addition, for $\lambda=0$, the FTS theory shows that the scaling transformation of $S$ should satisfy~\cite{CaoXuanmin2018}:
\begin{equation}
    S(0,L,R)=\frac{c}{6}\ln b+S(0,Lb^{-1},Rb^r),
    \label{eq:entropy_rg}
\end{equation}
in which $b$ is the rescaling factor. Choosing $b=R^{-1/r}$ yields
\begin{equation}
    S(0,L,R)=-\frac{c}{6r}\ln R+\mathcal{F}_0(LR^{1/r}),
    \label{eq:entropy_fts}
\end{equation}
where $\mathcal{F}_0$ is a scaling function. For the present model, $r=2$ and the scaling variable $L$ should be rescaled as $LR^{1/2}$, or equivalently $RL^2$.

\section{Entanglement scaling under longitudinal measurements}\label{s3}

Here we study the effect of longitudinal measurement on the FTS form of the entanglement entropy. To isolate the contribution of measurements to the entanglement entropy, we define
\begin{equation}
    D_Z(\lambda,L,R)\equiv S(0,L,R)-S_Z(\lambda,L,R).
    \label{eq:loss}
\end{equation}
$D_Z(\lambda,L,R)$ quantifies the measurement-induced change in the entanglement entropy.

\subsection{Scaling in the critical ground state}\label{s3a}

We first investigate the effects of weak longitudinal measurements on the entanglement scaling of the critical ground state. In this case, $D_Z(\lambda,L,0)$ reduces to $D_Z(\lambda,L,0)=S(0,L,0)-S_Z(\lambda,L,0)$.

To determine the scaling properties of the measurement strength, we consider the longitudinal measurement operator in the weak-measurement regime. According to Eq.~\eqref{eq:kraus}, the measurement operator $K_{Z,+}$ is proportional to $\prod_j(\mathbb{I}+\lambda Z_j)$, whose expansion to first order in $\lambda$ gives a perturbation proportional to $\lambda\sum_j Z_j$. In the continuum field-theoretic description, this perturbation corresponds to the Ising spin field $\sigma$ with scaling dimension $\Delta_\sigma=1/8$, localized at a fixed imaginary-time slice. The corresponding RG eigenvalue is given by~\cite{YangZhou2023}
\begin{equation}
    y_Z=1-\Delta_\sigma=\frac{7}{8}.
    \label{eq:yz}
\end{equation}
The positive value of $y_Z$ indicates that longitudinal measurements constitute a relevant defect perturbation. Under the rescaling with factor $b$, $\lambda$ transforms according to $\lambda\rightarrow\lambda b^{y_Z}$. When $b=L$, this scaling transformation gives rise to the dimensionless scaling variable $\lambda L^{7/8}$. Accordingly, one can obtain the equilibrium scaling form of $D_Z(\lambda,L,0)$ as
\begin{equation}
D_Z(\lambda,L,0)=\mathcal{F}_Z(\lambda L^{7/8}),
    \label{eq:static}
\end{equation}
where $\mathcal{F}_Z$ is a scaling function satisfying $\mathcal{F}_Z(0)=0$. Note that in Ref.~\cite{YangZhou2023} only the dimension of \(\lambda\) was given; here we provide the equilibrium finite-size scaling.


\begin{figure}[tbp]
    \centering
    \includegraphics[width=\columnwidth]{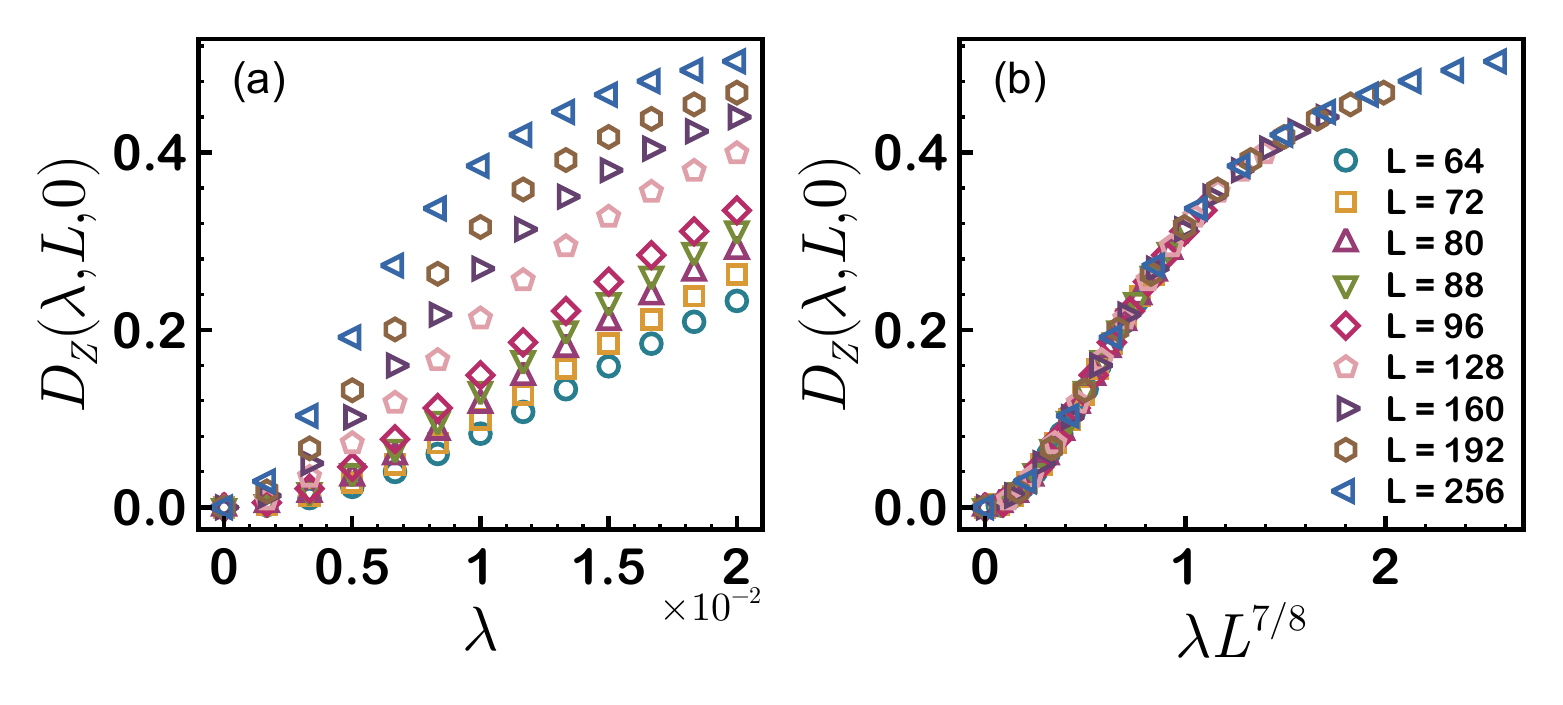}
    \caption{Entanglement scaling under longitudinal measurements. (a) Measurement-induced change in the half-chain entanglement entropy $D_Z(\lambda,L,0)$ of the critical ground state as a function of the measurement strength $\lambda$. (b) Data in (a) plotted against the rescaled measurement strength $\lambda L^{7/8}$.}
    \label{fig:longitudinal_critical}
\end{figure}

\begin{figure}[tbp]
    \centering
    \includegraphics[width=\columnwidth]{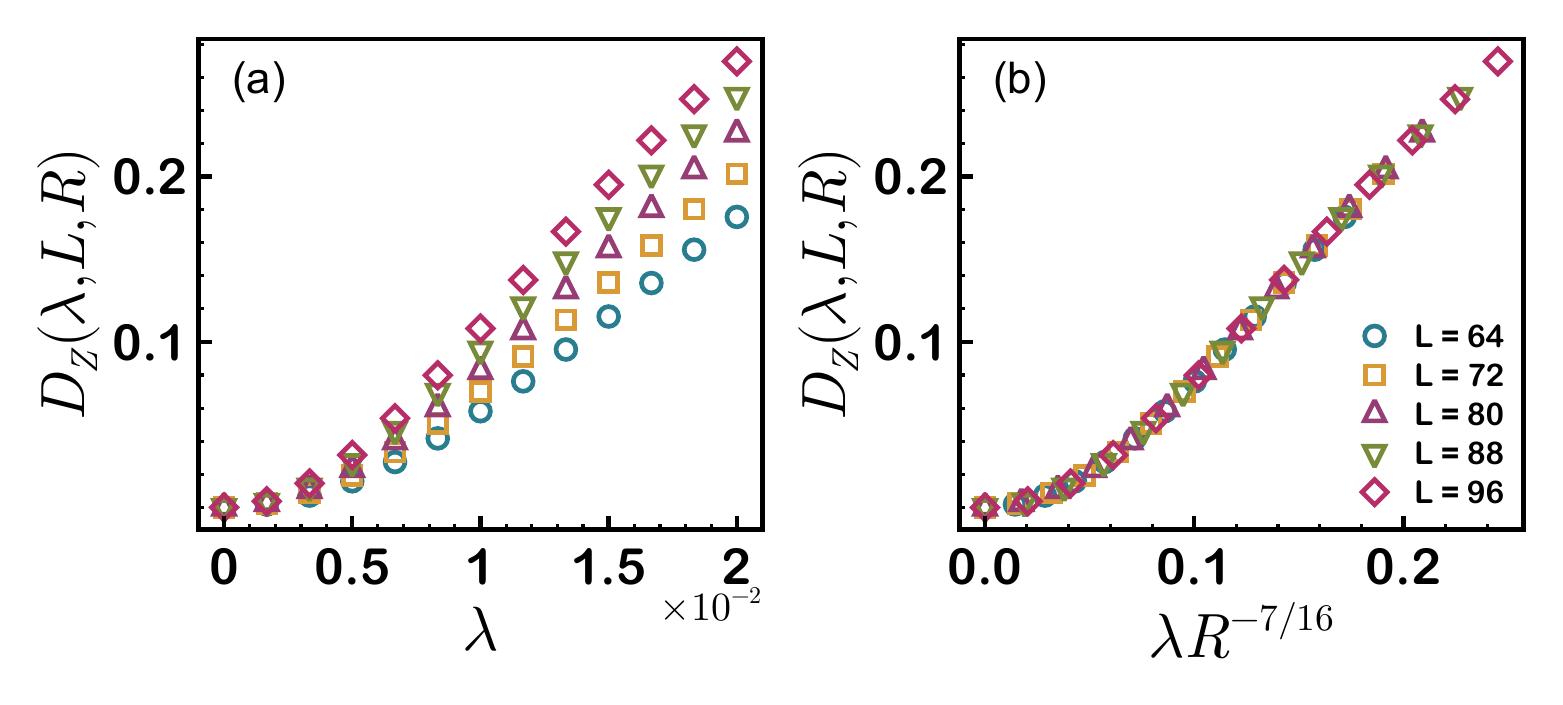}
    \caption{driven dynamics of entanglement entropy under longitudinal measurements. (a) Measurement-induced change in the half-chain entanglement entropy $D_Z(\lambda,L,R)$ of nonequilibrium states as a function of $\lambda$ at fixed $RL^2=30$. (b) Data in (a) plotted against the rate-dependent scaling variable $\lambda R^{-7/16}$.}
    \label{fig:longitudinal_FTS}
\end{figure}

Figure~\ref{fig:longitudinal_critical}(a) shows the numerical results of the dependence of $D_Z(\lambda,L,0)$ on $\lambda$ for different $L$. For a given measurement strength, $D_Z(\lambda,L,0)$ increases with the system size. When plotted against the rescaled measurement strength $\lambda L^{7/8}$, the data for different system sizes collapse onto a common curve, as shown in Fig.~\ref{fig:longitudinal_critical}(b). This result not only confirms the scaling form in Eq.~\eqref{eq:static}, but also verifies the scaling dimension of $\lambda$.


\subsection{FTS form of $D_Z(\lambda,L,R)$}\label{s3b}

Having characterized the effects of weak longitudinal measurements on the critical ground state, we now investigate how the measurement-induced change in entanglement entropy depends on the driving rate $R$ in nonequilibrium states generated by finite-rate driving. Of particular interest is whether the RG results for the measurement-induced defect identified in the critical ground state are reflected in nonequilibrium entanglement scaling.

Within the framework of FTS, the driving rate transforms under the scale transition with the factor $b$ as $R\rightarrow Rb^r$. Combining the scaling properties of the driving rate and measurement strength, one can expect that the scaling transformation of $D_Z(\lambda,L,R)$ should satisfy
\begin{equation}
    D_Z(\lambda,L,R)
    =D_Z(\lambda b^{y_Z},Lb^{-1},Rb^r).
    \label{eq:loss_rg}
\end{equation}
By choosing $b=R^{-1/r}$ and using $y_Z=7/8$ and $r=2$, we obtain the FTS form of $D_Z(\lambda,L,R)$ as
\begin{equation}
    D_Z(\lambda,L,R)
    =\mathcal{G}_Z\left(\lambda R^{-7/16},LR^{1/2}\right),
    \label{eq:longitudinal_fts}
\end{equation}
where $\mathcal{G}_Z$ is a scaling function satisfying $\mathcal{G}_Z(0,LR^{1/2})=0$.

To examine the predicted FTS behavior, we calculate $D_Z(\lambda,L,R)$ for different $L$ and $R$ with a fixed $RL^2=30$ as shown in Fig.~\ref{fig:longitudinal_FTS}(a). Upon rescaling $\lambda$ as $\lambda R^{-7/16}$, the curves of $D_Z(\lambda,L,R)$ versus $\lambda R^{-7/16}$ collapse onto a common curve, as shown in Fig.~\ref{fig:longitudinal_FTS}(b), confirming the FTS form of Eq.~\eqref{eq:longitudinal_fts}. We have thus extended the FTS theory to the driven dynamics of measurement-altered quantum criticality under longitudinal measurements.


\section{Entanglement scaling under transverse measurements}\label{s4}

We now turn to transverse measurements. It was shown that, in contrast to longitudinal measurements, the transverse measurement contributes to an exact marginal defect perturbation in the critical ground state~\cite{YangZhou2023}. The scaling dimension of the measurement strength $\lambda$ is $y_X=0$~\cite{YangZhou2023}. Consequently, the logarithmic entanglement scaling of the critical ground state is preserved under the transverse measurements with spatially uniform postselection preserve the when $0\leq\lambda<1$. In particular, for the half-chain entanglement entropy under open boundary conditions, the equilibrium scaling form is given by~\cite{YangZhou2023}
\begin{equation} S_X(\lambda,L,0)=\frac{c_{\mathrm{eff}}(\lambda)}{6}\ln L+O(1),
    \label{eq:x_equilibrium}
\end{equation}
where $c_{\mathrm{eff}}(\lambda)$ is the effective central charge, which varies continuously with the measurement strength. When $\lambda=0$, $c_{\mathrm{eff}}$ reduces to the usual case $c=1/2$.

Here we investigate the FTS form of the half-chain entanglement entropy. According to the FTS, when $R>L^{-r}$, the driving rate $R$, rather than the system size $L$, dominates the scaling behavior~\cite{CaoXuanmin2018}. Combining the scaling analyses above, we conjecture that $S$ obeys the dynamical scaling
\begin{equation}    S_X(\lambda,L,R)=-\frac{c_{\mathrm{eff}}(\lambda)}{6 r}\ln R+\mathcal{F}_X^\lambda(L^rR),
\label{eq:transverse_fts}
\end{equation}
in which $r=2$. Note that $\lambda$ in $\mathcal{F}_X$ now is just a dimensionless parameter, rather than a scaling variable. In addition, Eq.~(\ref{eq:transverse_fts}) is similar in form to Eq.~(\ref{eq:entropy_fts}), with the central charge $c$ in Eq. (\ref{eq:entropy_fts}) replaced by the effective one $c_{\mathrm{eff}}$.

\begin{figure}[tbp]
    \centering
    \includegraphics[width=\columnwidth]{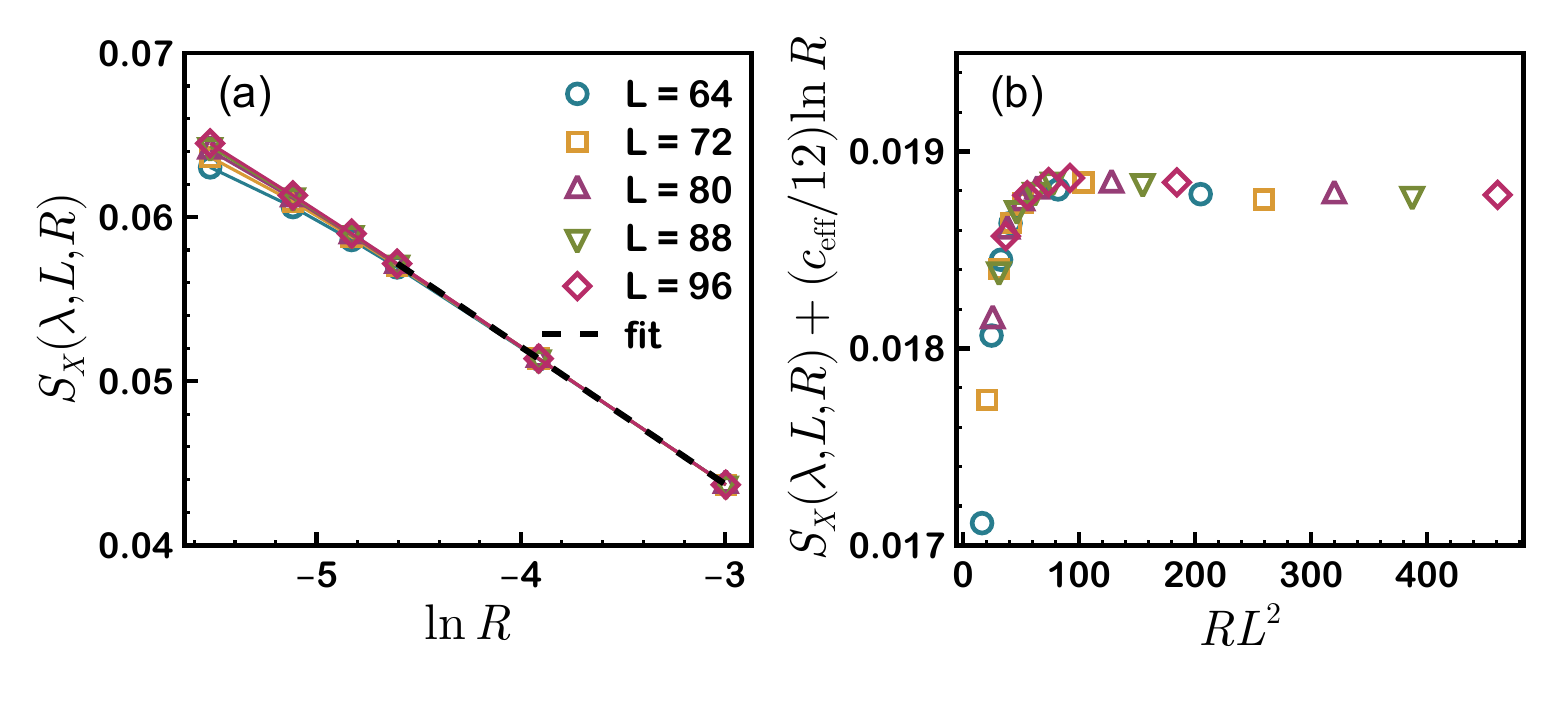}
    \caption{Entanglement scaling under transverse measurements with $R$. (a) Half-chain entanglement entropy $S_X(\lambda,L,R)$ versus $\ln R$ with a fixed $\lambda=0.4$. (b) Corresponding entanglement entropy after subtracting the leading logarithmic contribution $-(c_{\mathrm{eff}}/12)\ln R$, plotted as a function of $RL^2$.}
    \label{fig:x_collapse_R}
\end{figure}

To examine Eq.~\eqref{eq:transverse_fts}, we calculate the driven dynamics of $S$ for different $L$. The curves of $S$ versus $\ln R$ for different $L$ with $\lambda=0.4$ are shown in Fig.~\ref{fig:x_collapse_R} (a). From Fig.~\ref{fig:x_collapse_R} (a), one can find that for large $R$, $S$ does not depend on $L$, while for small $R$, the curves deviate from each other. In large-$R$ range, $S\propto \ln R$. By fitting the curve for large $R$ with a linear function, we find that the coefficient is $-0.008372$, which is close to the value of $-c_{\mathrm{eff}}(0.4)/12=-0.008222$~\cite{YangZhou2023}. These results demonstrate that for large $R$, $S\simeq c_{\mathrm{eff}}(\lambda)/12+c$ with $c$ being a nonuniversal constant.

In addition, by rescaling $S$ and $R$ as $S+(c_{\mathrm{eff}}/12)\ln R$ and $RL^2$, respectively, we find that the rescaled curves collapse well onto each other, as shown in Fig.~\ref{fig:x_collapse_R} (b). These results confirm Eq.~\eqref{eq:transverse_fts} for a fixed $\lambda$.

\begin{figure}[tbp]
    \centering
    \includegraphics[width=\columnwidth]{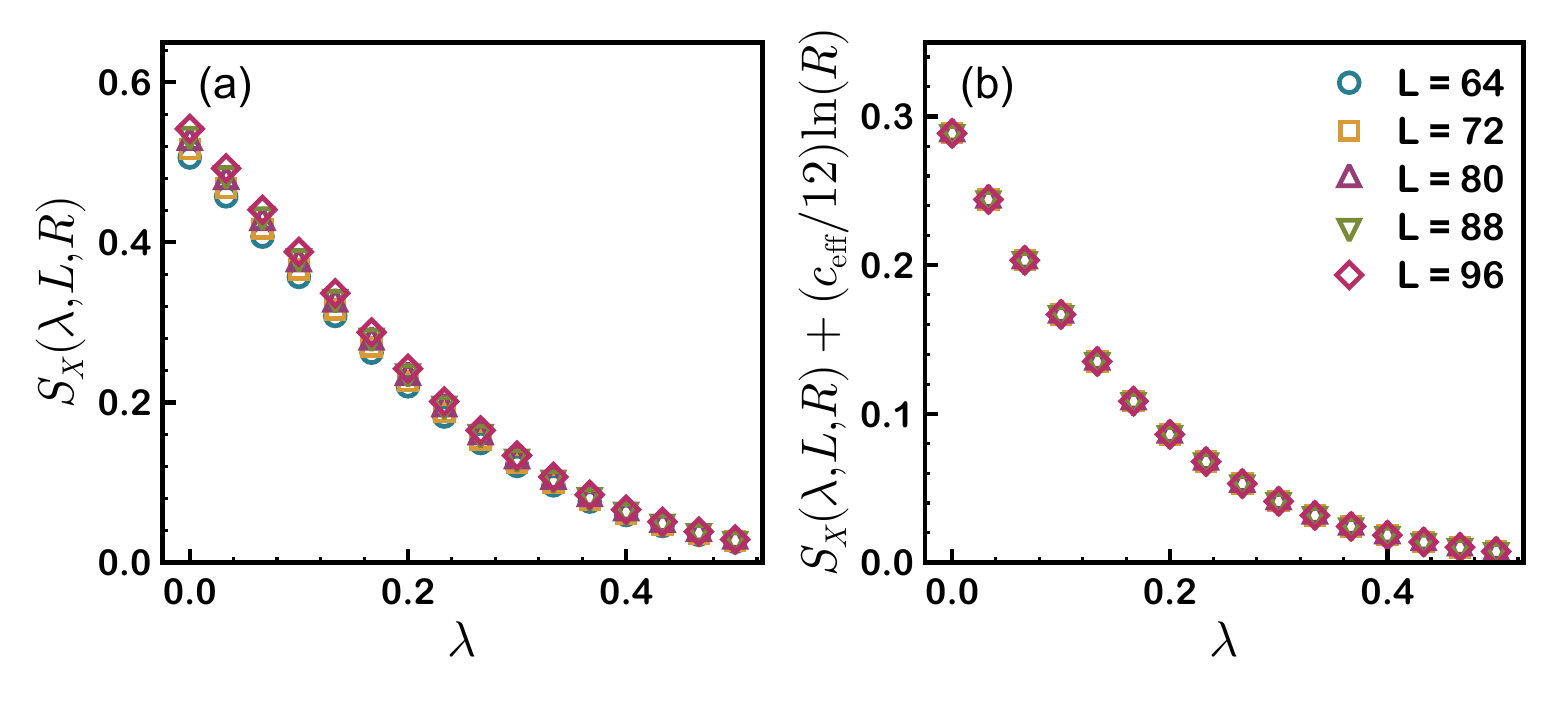}
    \caption{Entanglement scaling under transverse measurements with $\lambda$. (a) Half-chain entanglement entropy $S_X(\lambda,L,R)$ versus $\lambda$ for different $L$ with a fixed $RL^2=30$. (b) Corresponding results after subtracting the leading logarithmic contribution $-(c_{\mathrm{eff}}(\lambda)/12)\ln R$ from the entanglement entropy in (a).}
    \label{fig:x_collapse_lambda}
\end{figure}

Furthermore, we explore the effects induced by different $\lambda$. Fig.~\ref{fig:x_collapse_lambda} (a) shows the numerical results of $S$ versus $\lambda$ for different $L$ with a fixed $RL^2=30$. By subtracting $c_{\mathrm{eff}}/12$ from $S$, we find from Fig.~\ref{fig:x_collapse_lambda} (b) that these curves match with each other well. These results demonstrate that $\lambda$ is indeed a dimensionless parameter in nonequilibrium scaling, just as it is in equilibrium scaling.

\section{Summary and discussion}\label{s5}

In this work, we have investigated the driven critical dynamics of the measurement-altered quantum criticality. By using the one-dimensional transverse-field Ising model, we have successfully generalized the FTS theory into the field of measurement-altered quantum criticality for both longitudinal and transverse measurements.

For longitudinal measurements, we have shown that the measurement-induced change in entanglement entropy in the critical ground state exhibits scaling as a function of $\lambda L^{7/8}$. In nonequilibrium dynamics, our numerical results support a joint FTS form in terms of $\lambda R^{-7/16}$ and $LR^{1/2}$ in the weak-measurement regime. By contrast, under transverse measurements, the entanglement entropy retains its logarithmic scaling with the driving rate, with a measurement-dependent coefficient $-c_{\mathrm{eff}}(\lambda)/12$. The dependence of the effective central charge on the measurement strength is in qualitative agreement with the equilibrium prediction~\cite{YangZhou2023}.

Our analysis is restricted to spatially uniform postselected measurement outcomes. For further investigations, it would be interesting to explore how the FTS of entanglement is affected by nonuniform measurement outcomes and by averaging over measurement outcomes according to the Born rule. Another natural direction is to extend the present study to other quantum critical systems and examine how different measurement-induced defect perturbations manifest themselves in nonequilibrium scaling. Such investigations may further clarify the interplay between quantum measurements and universal nonequilibrium critical dynamics.

\begin{acknowledgments}
This work was supported by and Quantum Science and Technology-National Science and Technology Major Project (Grant No.2025ZD0300400), the National Natural Science Foundation of China (Grants Nos. 12675053 and 12222515), the Research Center for Magnetoelectric Physics of Guangdong Province (Grant No. 2024B0303390001), the Guangdong Provincial Key Laboratory of Magnetoelectric Physics and Devices (Grant No. 2026B1212170049).
\end{acknowledgments}

\bibliographystyle{apsrev4-1}
\normalem

\bibliography{Ref}

\end{document}